\RequirePackage{fix-cm} 
\RequirePackage{float} 
\documentclass{iopjournal}

\usepackage{amsmath, amssymb, amsthm}
\usepackage{mathtools}
\usepackage{tikz}
\usepackage{pgfplots}
\pgfplotsset{compat=1.18}
\usepackage[capitalise,noabbrev]{cleveref} 

\renewcommand{\articletype}[1]{{\vspace*{-8mm}\noindent \Large \sf \phantom{Journal Name}}\par
  \vspace*{8mm}\noindent{\scriptsize \sf \bfseries \phantom{\MakeUppercase{#1}}}}

\newcommand{\calO}{\mathcal{O}}

\newtheorem{thm}{Theorem}[section]
\newtheorem{lem}[thm]{Lemma}

\theoremstyle{definition}
\newtheorem{defn}[thm]{Definition}
\theoremstyle{remark}

\crefname{thm}{Theorem}{Theorems}
\crefname{lem}{Lemma}{Lemmas}
\crefname{prop}{Proposition}{Propositions}
\crefname{cor}{Corollary}{Corollaries}
\crefname{defn}{Definition}{Definitions}
\crefname{rem}{Remark}{Remarks}
\AddToHook{env/lem/begin}{\crefalias{thm}{lem}}
\AddToHook{env/prop/begin}{\crefalias{thm}{prop}}
\AddToHook{env/cor/begin}{\crefalias{thm}{cor}}
\AddToHook{env/defn/begin}{\crefalias{thm}{defn}}
\AddToHook{env/rem/begin}{\crefalias{thm}{rem}}

\begin{document}

\articletype{Paper}

\title{Ergodicity of the SAMC Sampler for Fully Packed Chain-Ring Polymer Melts}

\author{Jason Cantarella$^1$\orcid{0000-0002-0613-6131} and Seth Nelson$^1$\orcid{0009-0008-7550-0719}}

\affil{$^1$Department of Mathematics, University of Georgia, Athens, GA 30602, USA}

\email{Jason.Cantarella@uga.edu, Seth.Nelson@uga.edu}


\begin{abstract}
We give natural conditions under which the Self-Assembly Monte Carlo sampler for configurations of chains and rings in a graph is ergodic. In particular, we prove that SAMC is ergodic on rectangular boxes in the cubic lattice with an even number of vertices. We use SAMC sampling to re-examine computational results of Dai and Doyle on the relationship between knot probability and knot complexity in confined self-avoiding knots, finding a master curve relating the two for random Hamiltonian cycle knots in approximately spherical domains on the diamond and cubic lattices. Neither lattice type nor domain shape changes the master curve.
\end{abstract}

\section{Introduction}
\label{sec:intro}

Densely packed polymer melts pose a fascinating simulation challenge in statistical physics. The relaxation time under local moves for a nearly-packed configuration with $N$ monomers is at least $O(N^3)$~\cite{degennesReptationPolymerChain1971}, so algorithms with nonlocal moves have been pursued since the 1980's~\cite{mansfieldMonteCarloStudies1982,olajSimulationChainArrangement1982,maddenNumericalTestsPseudoreactive1988,deutschLongRangeMoves1997}. Despite the obvious utility of these methods and the relative ease of proving uniformity, ergodicity has been quite difficult to establish~\cite{mansfieldKnotsHamiltonCycles1994,sokalMonteCarloMethods1995,oberdorfSecondaryStructuresLong2006,mansfieldUnbiasedSamplingLattice2006,jacobsenUnbiasedSamplingGlobular2008,jacobsenDemixingCompactPolymers2010}. Even for single unconfined chains the question is delicate: local length-conserving moves for self-avoiding walks are not ergodic~\cite{madrasNonergodicityLocalLengthconserving1987}, and the ergodic classes of the BFACF moves for polygons in the simple cubic lattice are exactly the knot types~\cite{jansevanrensburgBFACFAlgorithmKnotted1991}. In this paper, we prove ergodicity for the Self-Assembly Monte Carlo (SAMC) Markov chain recently introduced by Fornasa, Slongo and Micheletti~\cite{fornasaSelfassemblyMonteCarlo2026}.

SAMC samples fully packed (but self-avoiding) configurations inside rectangular lattice boxes consisting of $k \geq 1$ chains and an arbitrary number of rings (that is, spanning subgraphs where $2k$ vertices have degree 1 and the rest have degree 2). Transitions between configurations are a variant of Mansfield's \emph{backbite} or~\emph{end-attack} move-- at an endpoint $v$ of a chain we select an incident edge $vv'$ and add it to the chain, then delete an occupied edge which is incident to $v'$, as in~\cref{fig:backbite}. We refer to such moves as \textit{swaps}. When $v'$ lies on the same chain as $v$ and no ring splits off, a swap is a P\'osa rotation~\cite{posaHamiltonianCircuitsRandom1976}. This move always keeps the number of chains fixed, but may increase or decrease the number of rings by one, depending on whether $v'$ is part of a ring or a chain and which incident edge to $v'$ is selected.

\definecolor{bbIndigo}{HTML}{1B1F8A}
\definecolor{bbLavender}{HTML}{D1D3F2}
\definecolor{bbRed}{HTML}{FF0000}
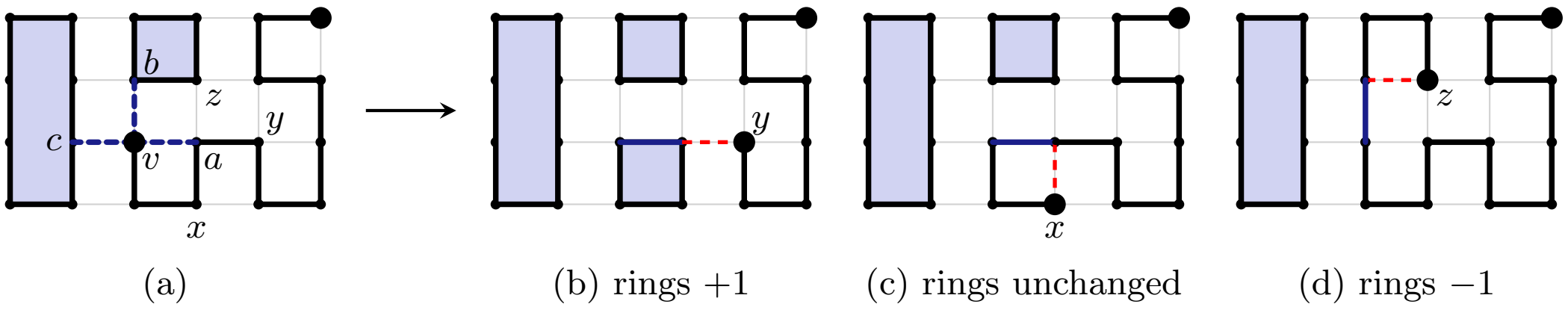
\begin{figure}
\centering
\begin{tikzpicture}[
    lat/.style={gray!35, line width=0.4pt},
    conf/.style={line width=1.4pt, line cap=round, line join=round},
    ring/.style={conf, fill=bbLavender},
    added/.style={conf, bbIndigo},
    toadd/.style={line width=1.4pt, line cap=round, bbIndigo, dash pattern=on 2.5pt off 2pt},
    gone/.style={line width=1pt, bbRed, dash pattern=on 2.5pt off 2pt},
    dot/.style={circle, fill=black, inner sep=0pt, minimum size=2.6pt},
    endpt/.style={circle, fill=black, inner sep=0pt, minimum size=5.5pt},
    lbl/.style={font=\small},
    captext/.style={font=\small, align=center},
  ]
  \newcommand{\lattice}{%
    \draw[lat] (0,0) grid (5,3);
    \foreach \x in {0,...,5} \foreach \y in {0,...,3} \node[dot] at (\x,\y) {};}
  \newcommand{\ringB}{\filldraw[ring] (0,0) -- (1,0) -- (1,3) -- (0,3) -- cycle;}
  \newcommand{\ringA}{\filldraw[ring] (2,2) -- (3,2) -- (3,3) -- (2,3) -- cycle;}
  \newcommand{\chainright}{(4,1) -- (4,0) -- (5,0) -- (5,2) -- (4,2) -- (4,3) -- (5,3)}

  \begin{scope}[scale=0.55]
    \lattice
    \ringB \ringA
    \draw[conf] (2,1) -- (2,0) -- (3,0) -- (3,1) -- \chainright;
    \draw[toadd] (2,1) -- (3,1);
    \draw[toadd] (2,1) -- (2,2);
    \draw[toadd] (2,1) -- (1,1);
    \node[endpt] at (2,1) {};
    \node[endpt] at (5,3) {};
    \node[lbl] at (2.27,0.7) {$v$};
    \node[lbl] at (3.27,0.7) {$a$};
    \node[lbl, below=1pt] at (3,0) {$x$};
    \node[lbl] at (4.27,1.3) {$y$};
    \node[lbl] at (2.27,2.3) {$b$};
    \node[lbl] at (3.28,1.72) {$z$};
    \node[lbl] at (0.7,1.0) {$c$};
    \node[captext] at (2.5,-1.3) {(a)};
  \end{scope}

  \draw[-stealth, thick] (3.15,0.83) -- (3.95,0.83);

  \begin{scope}[xshift=4.3cm, scale=0.55]
    \lattice
    \ringB \ringA
    \filldraw[ring] (2,1) -- (2,0) -- (3,0) -- (3,1) -- cycle;
    \draw[added] (2,1) -- (3,1);
    \draw[gone] (3,1) -- (4,1);
    \draw[conf] \chainright;
    \node[endpt] at (4,1) {};
    \node[endpt] at (5,3) {};
    \node[lbl] at (4.27,1.3) {$y$};
    \node[captext] at (2.5,-1.3) {(b) rings $+1$};
  \end{scope}

  \begin{scope}[xshift=7.6cm, scale=0.55]
    \lattice
    \ringB \ringA
    \draw[conf] (3,0) -- (2,0) -- (2,1);
    \draw[added] (2,1) -- (3,1);
    \draw[gone] (3,1) -- (3,0);
    \draw[conf] (3,1) -- \chainright;
    \node[endpt] at (3,0) {};
    \node[endpt] at (5,3) {};
    \node[lbl, below=1pt] at (3,0) {$x$};
    \node[captext] at (2.5,-1.3) {(c) rings unchanged};
  \end{scope}

  \begin{scope}[xshift=10.9cm, scale=0.55]
    \lattice
    \ringB
    \draw[gone] (2,2) -- (3,2);
    \draw[conf] (2,2) -- (2,3) -- (3,3) -- (3,2);
    \draw[conf] (2,1) -- (2,0) -- (3,0) -- (3,1) -- \chainright;
    \draw[added] (2,1) -- (2,2);
    \node[endpt] at (3,2) {};
    \node[endpt] at (5,3) {};
    \node[lbl] at (3.28,1.72) {$z$};
    \node[captext] at (2.5,-1.3) {(d) rings $-1$};
  \end{scope}

\end{tikzpicture}
\caption{The SAMC backbite move. Chains are drawn in black with their endpoints as large dots,
and rings are filled. (a)~A fully packed state on a $6 \times 4$ box with one chain and two
rings. A move at the endpoint $v$ adds a lattice edge (dashed) from $v$ to a neighbor
and deletes one of that neighbor's previous edges. Here $v$ has three
free neighbors: $a$ on its own chain, $b$ on one ring and $c$ on the other, so there are six
possible moves, and they realize all three outcomes. (b)~Adding $va$ and deleting $ay$ closes
the end of the chain off into a new ring. (c)~Adding $va$ and deleting $ax$ instead re-routes
the chain, which now ends at $x$; the number of rings is unchanged. (d)~Adding $vb$ and
deleting $bz$ opens the ring through $b$ into the chain, which now ends at $z$. Deleting
$b$'s other edge, or attacking $c$ instead, also removes a ring. In (b)--(d) the added edge
is solid and the deleted edge is dashed.}
\label{fig:backbite}
\end{figure}

Fornasa et al.\ used the SAMC algorithm to reveal fascinating features of entangled systems in very large configurations with up to $\sim 10^9$ bonds. They found that in large systems, the chain consumes about $90\%$ of the volume. Further, they analyzed the knotting of the chain, showing that the linear component contains frequent localized knots. They give persuasive experimental evidence supporting ergodicity of the sampler on rectangular boxes inside the cubic lattice in 3d, but report that ``a general proof is lacking''. 

In this paper, we solve this problem by giving a general criterion for ergodicity of SAMC: if we think of the lattice box as a ``host graph'' $G$, then 
\begin{thm}\label{thm:samc-connected}
Let $k \geq 1$. If $G$ is a finite, simple, connected, bipartite graph with a spanning subgraph $F$ which is a union of rings of length $> 2k$, then any two fully packed configurations inside $G$ with $k$ chains and an arbitrary number of rings are connected by a finite sequence of swaps.
\end{thm}
This proves irreducibility for any SAMC transition rule that assigns positive probability to every legal swap. A positive probability of remaining in the current state also ensures aperiodicity, and hence ergodicity on this finite state space. A fixed positive holding probability can always be added without changing the stationary distribution; when discussing ergodicity below, we assume this aperiodicity condition.

In particular, for $1 \leq k < |V(G)|/2$, the theorem applies to rectangular lattice boxes with at least two side lengths greater than one: with open boundary conditions the number of vertices must be even, and with periodic boundary conditions all side lengths must be even. These boxes are bipartite and admit a Hamiltonian cycle, which supplies the required spanning subgraph $F$. This covers the experiments in~\cite{fornasaSelfassemblyMonteCarlo2026}. More importantly, it also unlocks SAMC as a tool for investigating irregular confinement regions such as viral capsids, cell nuclei, and regions with obstacles or alternative potentials such as bending stiffness or local alignment of strands. In all of these cases, the additional constraints will likely slow convergence. Without our ergodicity theorem, slow convergence would be indistinguishable from a starting configuration which could not explore the entire space. We give an example calculation for approximate spherical confinement below, testing Dai and Doyle's ``universal curve'' for knot probability and complexity~\cite{daiUniversalKnotSpectra2018} at larger filling densities on two different lattices.

The question of whether ergodicity can be established for Mansfield's original backbite sampler for Hamiltonian chains on lattices, or on similar non-local samplers for Hamiltonian cycles, is a serious and difficult one, and we do not solve it here. See the recent papers of Kazazi~\cite{kazaziConnectivityReconfigurationGraph2026, kazaziReconfigurationHamiltonianCycles2026,kazaziReconfigurationHamiltonianCycles2025} for the latest progress on this problem. Much more is known for dense graphs: Kleer, Patel and Stroh~\cite{kleerSwitchbasedMarkovChains2020} proved that switches of bounded size connect the Hamiltonian cycles of any graph on $n$ vertices with minimum degree at least $n/2+7$, and Kazazi~\cite{kazaziBackbiteReconfigurationHamiltonian2026} has just proved that backbites connect the Hamiltonian paths of any graph satisfying Ore's condition.

Our proof follows a strategy that has been used before. Zhang, Garoni and Deng~\cite{zhangWormAlgorithmFullypacked2009} and Liu, Deng and Garoni~\cite{liuWormMonteCarlo2011} proved ergodicity of worm algorithms~\cite{prokofevWormAlgorithmsClassical2001} for the fully packed loop model on the honeycomb lattice and on bipartite cubic graphs. A worm step can add an edge at a defect of degree one or delete an edge at a defect of degree three, so a swap is two consecutive worm steps. Their proofs, like ours, increase the overlap with a fixed fully packed configuration, and Liu, Deng and Garoni move defects along alternating paths much as we do in \cref{lem:gap-transport}. Their worm, however, may close up into a configuration with no chain and may stop at defects of degree three. These extra states remove the obstructions handled in \cref{lem:completion}, and their arguments also use the fact that the graph is cubic. The proofs of Kleer, Patel and Stroh and of Kazazi also increase the overlap with a fixed Hamiltonian cycle, passing through $2$-factors on the way, but they rely on the density of the graph, while lattice regions are sparse. Finally, for $k=1$ a swap is the main step of a Markov chain that Jerrum and Sinclair~\cite{jerrumFastUniformGeneration1990} proposed for graphs with a prescribed degree sequence. When every degree is $2$, its states are subgraphs of the complete graph, among them the $2$-factors, and they note that it is irreducible.

\section{Proof}
\label{sec:proof}

We now proceed to the proof.\footnote{We note that a Lean 4 verification of the main theorem and supporting lemmas is available at~\cite{cantarellaConnectivitySAMCState2026}; this may suffice for some readers.} We start by recalling some definitions and establishing some notation.  

\begin{defn}
	We call $F \subseteq G$ a $2$-factor if it is a spanning subgraph of $G$ so that each vertex has degree $2$.
\end{defn}

Throughout this section, $k \geq 1$ and $G$ is a finite, simple, connected, bipartite graph containing a $2$-factor $T$, so that all cycles of $T$ have size greater than $2k$. A \textit{state} $\Gamma \subseteq G$ is a spanning subgraph consisting of rings and chains, each chain having at least one edge. The set $\calO_k(G)$ is the set of states with $k$ chains; equivalently, exactly $2k$ vertices have degree $1$ and all remaining vertices have degree $2$. For a particular state $\Gamma$, we refer to an edge of $G$ as occupied if it is contained in $\Gamma$, otherwise it is unoccupied. For a particular state $\Gamma$, and $x$ an endpoint in that state, a swap is a move in which we delete an edge $yz$ from $\Gamma$ for $y$ a neighbor of $x$ in $G$ with $xy$ unoccupied, and add the edge $xy$ to $\Gamma$, so that the result is again a state. We denote such a move by $+xy-yz$. We will often use terms like $\Gamma$-edge or $C$-edge in order to specify that an edge belongs to a particular subgraph of $G$.

In this move, $x$ gains one incident edge, $z$ loses one, and all other degrees are unchanged. Thus the swap is valid precisely when $z$ has degree $2$ before the move. It preserves the number of endpoints and reverses by the swap $+zy-yx$, acting at the new endpoint $z$.

For this proof, we will also need the edge overlap function, which records how close a particular state $\Gamma$ is to the reference $2$-factor $T$.

\begin{defn}
	The edge overlap function $q$ is
	$$
		q(\Gamma) \coloneqq |\Gamma \cap T|.
	$$
\end{defn}

For a state $\Gamma$, we will refer to a swap or a sequence of moves as \textit{improving} if the resulting state $\Gamma'$ satisfies $q(\Gamma') > q(\Gamma)$. With this in mind, we introduce the notion of a neighborhood.

\begin{defn}
	Let $\Gamma$ be a state in $G$. We define
		\[ N(\Gamma) \coloneqq \{ \Gamma' \in \mathcal{O}_k(G): q(\Gamma') \le q(\Gamma), \; \text{and} \; \Gamma \to \Gamma' \; \text{by swaps} \}. \]
	This is known as the neighborhood of $\Gamma$. The bound on $q$ applies only to the final state $\Gamma'$; intermediate states in the swap sequence are unrestricted.
\end{defn}

Observe that neighborhoods are ordered by containment, and in fact $N(\Gamma) \supseteq N(\Gamma')$ if $\Gamma$ communicates with $\Gamma'$ by a sequence of swaps, and $q(\Gamma) \ge q(\Gamma')$. Maximality will always mean maximal under inclusion among the neighborhoods of states in $\calO_k(G)$. In particular, if $N(\Gamma)$ is maximal, no sequence of swaps from $\Gamma$ can increase $q$: an improving state $\Delta$ would give $N(\Gamma) \subsetneq N(\Delta)$.

With these definitions in hand, we are ready to begin. The main theorem we prove is in fact somewhat stronger than Theorem \ref{thm:samc-connected}.

\begin{thm} \label{thm:main}
	Let $k \geq 1$ and let $G$ be a finite, simple, connected, bipartite graph containing a $2$-factor $T$ with each cycle in $T$ of size greater than $2k$. Then there is a unique maximal neighborhood in $\calO_k(G)$. It equals $N(T \setminus D)$ for every set $D$ of $k$ edges of $T$ for which $T \setminus D \in \calO_k(G)$.
\end{thm}

\begin{proof}
	At least one state $T \setminus D$ exists: choose $k$ pairwise nonincident edges on any cycle of $T$. Since there are finitely many states, there is at least one maximal neighborhood. We need three critical lemmas. Under the assumption that $\Gamma$ is a state of $k$ chains with maximal neighborhood,

	\begin{enumerate}
		\item[(i)] In Lemma \ref{lem:completion} we prove $\Gamma$ must be a $2$-factor $F$ with $k$ edges removed. Additionally, the removed edge set $D$ is a subset of $T$.

		\item[(ii)] In Lemma \ref{lem:F-is-T}, we show that $F = T$.

		\item[(iii)] In Lemma \ref{lem:gap-states-connected}, we prove $T \setminus D$ and $T \setminus D'$ are related by a sequence of swaps whenever both are states in $\calO_k(G)$ obtained by removing $k$ edges of $T$.
	\end{enumerate}

	As a consequence, every maximal neighborhood takes the form $N(T \setminus D)$. All such gap states have the same overlap $q(T \setminus D)=|E(T)|-k$, so (iii) and the neighborhood containment observation imply that their neighborhoods are equal. Since at least one of these neighborhoods is maximal, every admissible $D$ represents the same unique maximal neighborhood.
\end{proof}

Now, as a corollary of this theorem, we obtain that SAMC is connected.

\begin{proof}[Proof of Theorem \ref{thm:samc-connected}]
	Let $\Gamma, \Gamma'$ be two states in $\calO_k(G)$. Each belongs to its own neighborhood. Since the family of neighborhoods is finite and ordered by inclusion, $\Gamma$ is contained in some maximal neighborhood $A$, and $\Gamma'$ is contained in some maximal neighborhood $B$. By \cref{thm:main}, $A=B$. Write this common neighborhood as $N(\Delta)$. By definition there are swap sequences from $\Delta$ to both $\Gamma$ and $\Gamma'$. Reversing the first and concatenating with the second gives a sequence from $\Gamma$ to $\Gamma'$. Thus SAMC is connected on $\calO_k(G)$.
\end{proof}

For the remainder of the proof, we color the edges of $\Gamma \setminus T$ red and the edges of $T \setminus \Gamma$ blue. The edges of $\Gamma \cap T$ are black.

\begin{lem}\label{lem:completion}
	Let $\Gamma \in \calO_k(G)$, and suppose that $N(\Gamma)$ is maximal. Then $\Gamma = F \setminus D$, where $F$ is a $2$-factor on $G$ and $D$ is a set of $k$ edges belonging to both $F$ and $T$.
\end{lem}
\begin{proof}
	We call an edge \textit{crossing} if it passes from an endpoint to a non-endpoint. We prove every endpoint $x$ has one of the two local pictures in \cref{fig:endpoint-cases}.

\begin{figure}[t]
\centering
\begin{tikzpicture}[ept/.style={circle, draw, fill=white, inner sep=1.8pt}]
	\draw[very thick] (0,0) -- (0,-1.3);
	\draw[very thick, blue] (0,0) -- (0,1.2);
	\node[ept, label=left:$x$] at (0,0) {};
	\node[ept] at (0,1.2) {};
	\node[rectangle, draw, fill=white, inner sep=2pt] at (0,-1.3) {};
	\draw[very thick, red] (5,0) -- (5,-1.3);
	\draw[very thick, blue] (5,0) -- (3.9,1) (5,0) -- (6.1,1);
	\node[ept, label=left:$x$] at (5,0) {};
	\node[ept] at (5,-1.3) {};
	\node[ept] at (3.9,1) {};
	\node[ept] at (6.1,1) {};
	\node at (0,-2) {Case 1};
	\node at (5,-2) {Case 2};
\end{tikzpicture}
\caption{The two possible local pictures at an endpoint $x$ of a state $\Gamma$ whose neighborhood $N(\Gamma)$ is
maximal, from the proof of \cref{lem:completion}. Endpoints of chains are drawn as open circles and degree-two vertices
as solid ones; the square in Case~1 may have degree one or two. Edges of $\Gamma \cap T$ are black, edges of $\Gamma \setminus T$ are red and edges of $T \setminus \Gamma$
are blue, where $T$ is the reference $2$-factor. Every red or blue edge at $x$ joins it to another endpoint. In Case~1
the edge of $\Gamma$ at $x$ lies in $T$. In Case~2 it does not, and neither edge of $T$ at $x$ is in $\Gamma$; the proof
shows that Case~2 never occurs.}
\label{fig:endpoint-cases}
\end{figure}
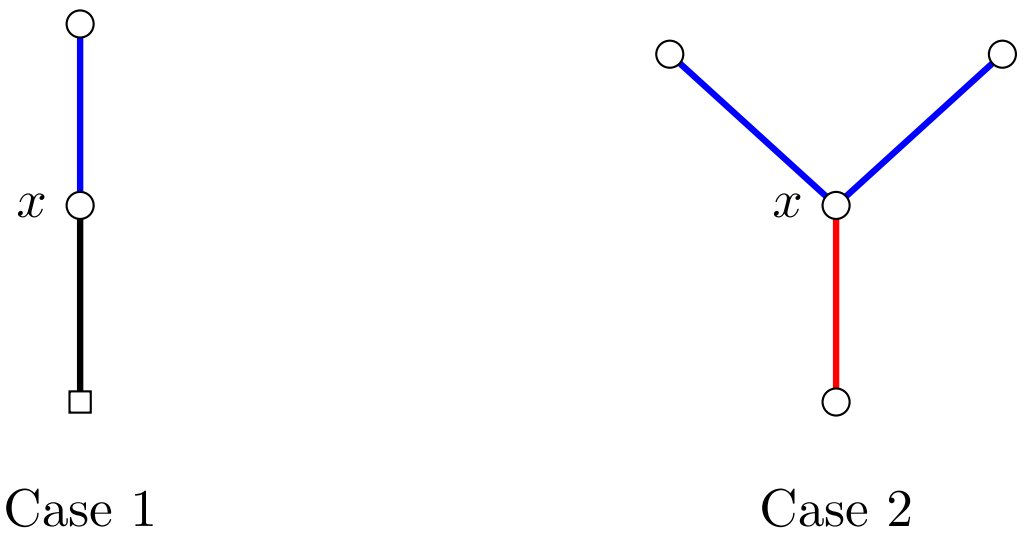

	It suffices to show there are no red or blue crossing edges. Indeed, suppose there are none. Since $x$ is degree $1$ in $\Gamma$ and degree $2$ in $T$, it sees at least one blue edge. If the $\Gamma$-edge of $x$ is in $T$, then we are in Case 1. Otherwise $x$ sees two blue non-crossing edges and one red non-crossing edge, which is Case 2. Let the number of blue crossing edges be $b$, and the number of red crossing edges be $r$.

	We first count at non-endpoints. Let $y$ be a non-endpoint incident to a blue crossing edge $xy$, with $x$ an endpoint. Every red edge $yz$ at $y$ must be crossing: otherwise $z$ has degree $2$, and the swap $+xy-yz$, acting at $x$, increases $q$, contradicting maximality. Since $y$ has degree $2$ in both $\Gamma$ and $T$, it has equally many red and blue incident edges. Thus the number of blue crossing edges at $y$ is at most the number of red crossing edges there. Summing gives $b \le r$. We now count at endpoints. Suppose an endpoint $x$ sees a red crossing edge $xy$. Then $x$ sees two blue edges. If one of these edges fails to be crossing, there is a blue edge $xz$ between two endpoints. The improving swap $+zx-xy$, acting at $z$, again contradicts maximality. Therefore both blue edges are crossing, giving $2r \le b$. Together the two inequalities imply $b=r=0$.

	We now show Case 2 never occurs. Suppose there is a Case 2 endpoint. Every cycle of $T$ contains a non-endpoint, since it has more than $2k$ vertices. Choose a Case 2 endpoint $x$, a non-endpoint $z$ on its $T$-cycle $C$, and a path along $C$ between them of minimum length over all such pairs. Write the red edge at $x$ as $xw$, as in \cref{fig:case-two}.

\begin{figure}[t]
\centering
\begin{tikzpicture}[ept/.style={circle, draw, fill=white, inner sep=1.8pt}]
	\draw[very thick, red] (-0.75,0) -- (0.75,0);
	\begin{scope}[xshift=-2.25cm]
		\draw[very thick, blue] (40:1.5) -- (0:1.5) -- node[left, black] {$e_n$} (320:1.5);
		\draw[thick, dotted] (40:1.5) arc (40:180:1.5) (215:1.5) arc (215:320:1.5);
		\draw[very thick] (215:1.5) -- node[right] {$e_0$} (180:1.5);
		\node[ept] at (215:1.5) {};
		\node[ept, fill=black, label=left:$z$] at (180:1.5) {};
		\node[ept] at (40:1.5) {};
		\node[ept] at (320:1.5) {};
		\node[ept, label=above right:$x$] at (0:1.5) {};
		\node at (0,0) {$C$};
	\end{scope}
	\begin{scope}[xshift=2.25cm]
		\draw[very thick, blue] (140:1.5) -- node[right, black] {$f$} (180:1.5) -- (220:1.5);
		\node[ept] at (140:1.5) {};
		\node[ept] at (220:1.5) {};
		\node[ept, label=above left:$w$] at (180:1.5) {};
	\end{scope}
\end{tikzpicture}
\caption{The configuration used to rule out Case~2 of \cref{fig:endpoint-cases} in the proof of \cref{lem:completion}.
The endpoint $x$ has a red edge $xw$, and $f$ is one of the two blue edges at $w$. The cycle $C$ of the reference
$2$-factor $T$ through $x$ contains a vertex $z$ that is not an endpoint, and the path along $C$ from $z$ to $x$ has
edges $e_0, \ldots, e_n$. The dotted arcs stand for the rest of $C$. Vertices and edge colors are drawn as in
\cref{fig:endpoint-cases}.}
\label{fig:case-two}
\end{figure}
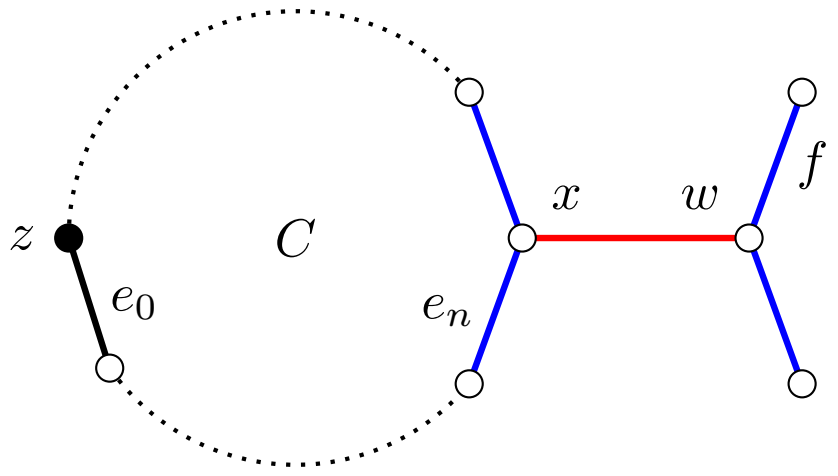

	Write this path as $v_0=z,\ldots,v_{n+1}=x$, with edges $e_i=v_iv_{i+1}$. Minimality makes every interior vertex a Case 1 endpoint: a non-endpoint or a Case 2 endpoint in the interior would give a shorter pair. The occupied edges at these vertices lie on $C$, and the path edges alternate occupied and unoccupied. The edge $e_0$ is occupied, since otherwise it would be a blue crossing edge, while $e_n$ is unoccupied since $x$ is Case 2. Thus $n$ is odd. Perform the swaps $+e_i-e_{i-1}$ for $i=1,3,\ldots,n$, acting at $v_{i+1}$ and pivoting at $v_i$. They move the degree-two vertex from $z$ to $x$, preserve $q$ and all red edges, and restore the degrees of every interior vertex.

	Let $f=wu$ be either blue edge at $w$. Before the path moves, $w$ and $u$ are endpoints because red and blue edges at endpoints are non-crossing. Both differ from $z$, and $u\ne x$ since $wx$ is red. Their degrees are therefore unchanged by the path moves. The red edge $wx$ remains occupied, so $wu$ remains unoccupied. Now the swap $+uw-wx$, acting at $u$ and deleting toward the degree-two vertex $x$, increases $q$, a contradiction.

	Therefore, each endpoint in $\Gamma$ is a Case $1$ endpoint. That is, it sees one black edge, and one blue non-crossing edge. Set $D$ to be the set of blue non-crossing edges at the endpoints. Then, $D \subseteq T$, $|D| = k$ (since there are $2k$ endpoints), and $\Gamma \cup D$ is a $2$-factor. 
\end{proof}

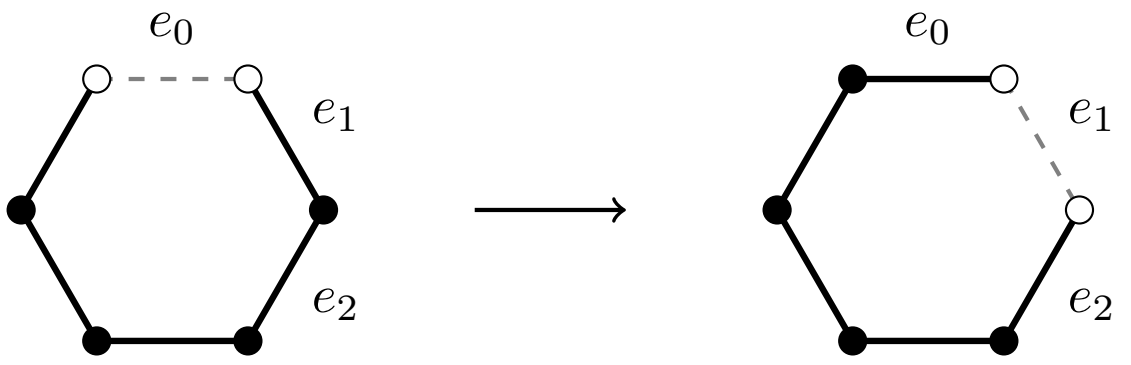
\begin{figure}[t]
\centering
\begin{tikzpicture}[ept/.style={circle, draw, fill=white, inner sep=1.8pt}, vtx/.style={ept, fill=black}]
	\begin{scope}
		\draw[very thick] (60:1) -- (0:1) -- (300:1) -- (240:1) -- (180:1) -- (120:1);
		\draw[thick, dashed, gray] (120:1) -- (60:1);
		\foreach \t in {300,240,180} \node[vtx] at (\t:1) {};
		\node[ept] at (120:1) {};
		\node[ept] at (60:1) {};
		\node[vtx] at (0:1) {};
		\node at (90:1.2) {$e_0$};
		\node at (30:1.25) {$e_1$};
		\node at (330:1.25) {$e_2$};
	\end{scope}
	\draw[->, thick] (2,0) -- (3,0);
	\begin{scope}[xshift=5cm]
		\draw[very thick] (0:1) -- (300:1) -- (240:1) -- (180:1) -- (120:1) -- (60:1);
		\draw[thick, dashed, gray] (60:1) -- (0:1);
		\foreach \t in {300,240,180} \node[vtx] at (\t:1) {};
		\node[vtx] at (120:1) {};
		\node[ept] at (60:1) {};
		\node[ept] at (0:1) {};
		\node at (90:1.2) {$e_0$};
		\node at (30:1.25) {$e_1$};
		\node at (330:1.25) {$e_2$};
	\end{scope}
\end{tikzpicture}
\caption{A slide. The edges $e_0, e_1, e_2$ are consecutive, $e_1$ and $e_2$ are occupied and $e_0$ is not. The swap
$+e_0 - e_1$ moves the gap (dashed) from $e_0$ to $e_1$. Occupied edges are solid, endpoints of chains are drawn as
open circles and the other vertices as solid ones.}
\label{fig:slide}
\end{figure}

Let $\Gamma$ be a state in $G$. Let $e_0=ab$, $e_1=bc$, $e_2=cd$ be consecutive edges of a simple path, with $a$ an endpoint of $\Gamma$. If $e_0$ is unoccupied and $e_1,e_2$ are occupied, the swap $+ab-bc$ is called a \textit{slide}, as in \cref{fig:slide}.

A \textit{gap} is an unoccupied edge of the host graph. We will often say that a gap \textit{covers} a particular edge $e$ or \textit{replaces} that edge if the edge is not occupied. In a state $F\setminus D$ obtained from a $2$-factor, both ends of every deleted $F$-edge are endpoints, and no two deleted edges share a vertex.

\begin{lem}\label{lem:gap-transport}
	Let $G$ be a finite simple graph and $\Gamma\in\calO_k(G)$. Let $P=v_0,\ldots,v_{n+1}$ be a simple path in $G$, with edges $e_i=v_iv_{i+1}$ for $0\leq i\leq n$ and $n\geq 1$. Suppose $v_0$ is an endpoint of $\Gamma$, $e_0$ is unoccupied, and $e_n$ is occupied. Assume that each interior vertex of $P$ has all its $\Gamma$-edges contained in $P$. Suppose also that there is an occupied edge $e_{n+1}=v_{n+1}c$, distinct from $e_n$, where either $c$ lies outside $P$ or $c=v_0$. Then there is a sequence of swaps leaving $e_0$ occupied and $e_n$ unoccupied, changing only edges of $P$.
\end{lem}
\begin{proof}
	The occupied edge $e_{n+1}$ serves as a guard and will not be changed. First suppose $e_0,\ldots,e_n$ alternate unoccupied and occupied, so $n$ is odd. Perform the swaps $+e_{j-1}-e_j$ for $j=n,n-2,\ldots,1$, in that order. The acting endpoint is $v_{j-1}$, and the far end $v_{j+1}$ of the deleted edge has degree two because $e_j$ and its guard $e_{j+1}$ are occupied. The guard is either the original one or an edge filled by the preceding swap. We end with $e_0$ occupied and $e_n$ unoccupied.

	In general, consecutive gaps on $P$ are impossible: their common interior vertex would have degree zero. If the path does not alternate, choose the first pair $e_j,e_{j+1}$ of consecutive occupied edges. Then $j<n$, and $e_0,\ldots,e_j$ alternate. Apply the preceding argument to this prefix, using $e_{j+1}$ as its guard, to fill $e_0$ and leave $e_j$ unoccupied. Its starting vertex $v_j$ is now an endpoint. Induct on the shorter path $e_j,\ldots,e_n$, with the original guard $e_{n+1}$. The filled edge $e_0$ lies outside this suffix and stays occupied. Every swap changes only edges of $P$, so the guard remains occupied, including when it closes the cycle at $v_0$.
\end{proof}

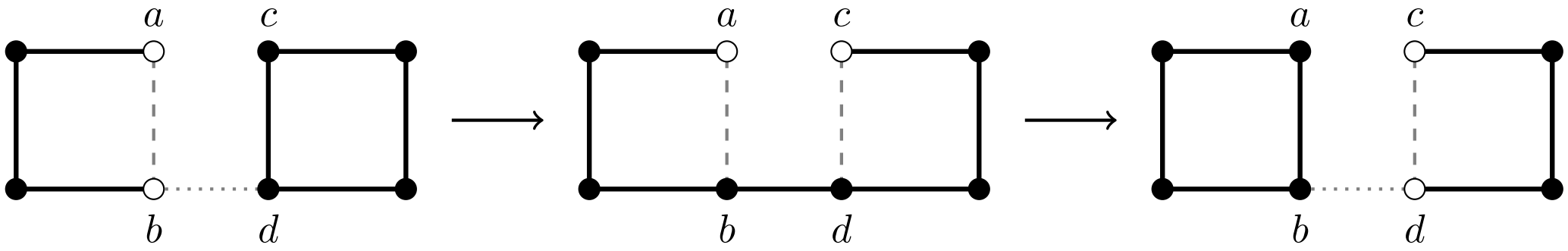
\begin{figure}[t]
\centering
\begin{tikzpicture}[ept/.style={circle, draw, fill=white, inner sep=1.8pt}, vtx/.style={ept, fill=black}]
	\begin{scope}
		\draw[very thick] (1.2,1.2) -- (0,1.2) -- (0,0) -- (1.2,0);
		\draw[thick, dashed, gray] (1.2,0) -- (1.2,1.2);
		\draw[very thick] (2.2,0) -- (3.4,0) -- (3.4,1.2) -- (2.2,1.2) -- cycle;
		\draw[thick, dotted, gray] (1.2,0) -- (2.2,0);
		\foreach \p in {(0,0), (0,1.2), (3.4,0), (3.4,1.2)} \node[vtx] at \p {};
		\node[ept, label=below:$b$] at (1.2,0) {};
		\node[ept, label=above:$a$] at (1.2,1.2) {};
		\node[vtx, label=below:$d$] at (2.2,0) {};
		\node[vtx, label=above:$c$] at (2.2,1.2) {};
	\end{scope}
	\draw[->, thick] (3.8,0.6) -- (4.6,0.6);
	\begin{scope}[xshift=5cm]
		\draw[very thick] (1.2,1.2) -- (0,1.2) -- (0,0) -- (1.2,0) -- (2.2,0) -- (3.4,0) -- (3.4,1.2) -- (2.2,1.2);
		\draw[thick, dashed, gray] (1.2,0) -- (1.2,1.2);
		\draw[thick, dashed, gray] (2.2,0) -- (2.2,1.2);
		\foreach \p in {(0,0), (0,1.2), (3.4,0), (3.4,1.2)} \node[vtx] at \p {};
		\node[vtx, label=below:$b$] at (1.2,0) {};
		\node[ept, label=above:$a$] at (1.2,1.2) {};
		\node[vtx, label=below:$d$] at (2.2,0) {};
		\node[ept, label=above:$c$] at (2.2,1.2) {};
	\end{scope}
	\draw[->, thick] (8.8,0.6) -- (9.6,0.6);
	\begin{scope}[xshift=10cm]
		\draw[very thick] (0,0) -- (1.2,0) -- (1.2,1.2) -- (0,1.2) -- cycle;
		\draw[very thick] (2.2,0) -- (3.4,0) -- (3.4,1.2) -- (2.2,1.2);
		\draw[thick, dashed, gray] (2.2,0) -- (2.2,1.2);
		\draw[thick, dotted, gray] (1.2,0) -- (2.2,0);
		\foreach \p in {(0,0), (0,1.2), (3.4,0), (3.4,1.2)} \node[vtx] at \p {};
		\node[vtx, label=below:$b$] at (1.2,0) {};
		\node[vtx, label=above:$a$] at (1.2,1.2) {};
		\node[ept, label=below:$d$] at (2.2,0) {};
		\node[ept, label=above:$c$] at (2.2,1.2) {};
	\end{scope}
\end{tikzpicture}
\caption{A transfer of the gap $ab$ on one cycle of the $2$-factor $F$ to the gap $cd$ on a neighboring cycle, across
the transfer edge $bd$ (dotted when unoccupied). The first swap, $+bd - dc$, joins the two cycles into one chain from
$a$ to $c$; the second, $+ab - bd$, closes the left-hand cycle into a ring. Gaps are dashed and occupied edges
solid; endpoints of chains are drawn as open circles and the other vertices as solid ones.}
\label{fig:transfer}
\end{figure}

For a state $F\setminus D$, a \textit{transfer} moves a gap $ab$ on one cycle of $F$ to an occupied edge $cd$ on another cycle across a $G$-edge $bd$, provided $c$ and $d$ both have degree $2$. The two swaps are $+bd-dc$ and $+ab-bd$, as in \cref{fig:transfer}. We call the connecting edge $bd$ the \textit{transfer edge}. The intermediate state uses $bd$, but the final state lies in $F$ again, with $ab$ filled and $cd$ deleted.

In addition, for \cref{lem:edge-swaps,lem:gap-states-connected}, we will need the following graph, $H$. Its vertices are the cycles of $F$, and two distinct cycles are adjacent when a $G$-edge joins them. Since $G$ is connected, $H$ is connected. We state the next lemma using only the hypotheses it needs, so that it can also be applied after deleting a cycle from the host graph.

\begin{lem}\label{lem:edge-swaps}
	Let $G$ be a finite, simple, connected, bipartite graph, let $k\geq 1$, and suppose $|V(G)|>2k$. Let $F$ be any $2$-factor of $G$ and let $D$ be a set of $k$ edges of $F$ such that $\Gamma=F\setminus D\in\calO_k(G)$. For every edge $f$ of $\Gamma$, there is a set $D'$ of $k$ edges of $F$, with $f\in D'$ and $F\setminus D'\in\calO_k(G)$, such that $F\setminus D$ and $F\setminus D'$ are connected by swaps.
\end{lem}
\begin{proof}
	Call a cycle \textit{stuck} if every vertex on it is an endpoint of the current state; otherwise it is \textit{unstuck}. A stuck cycle alternates occupied edges and gaps. On a cycle carrying a gap, being stuck is equivalent to having no available slides: if both endpoints and degree-two vertices occur, a boundary between them supplies a slide. A fully occupied cycle is unstuck.

	First suppose the cycle $C$ containing $f$ is unstuck and carries a gap. If $f$ has an occupied neighbor $e$, follow $C$ from $e$ through $f$ to a gap. Apply \cref{lem:gap-transport} in the reverse direction, using $e$ as the occupied guard, to cover $f$ by a gap. If $f$ has no occupied neighbors, choose an adjacent gap and follow $C$ away from $f$ to a degree-two vertex. Apply \cref{lem:gap-transport} to fill that gap, using the other occupied edge at the degree-two vertex as guard. The edge $f$ is unchanged and now has an occupied neighbor, so the preceding case applies. These moves change only edges of $C$.

	Now suppose $C$ is stuck. Choose a shortest path $C=C_0,\ldots,C_r$ in $H$ to an unstuck cycle. Such a cycle exists because $|V(G)|>2k$, so the state has a degree-two vertex. Pick a transfer edge $xy$ with $x\in C_r$ and $y\in C_{r-1}$. By minimality $C_{r-1}$ is stuck, so $y$ sees a gap $e$. Choose an occupied edge $e_1=xz$ on $C_r$, and let $e_0$ and $e_2$ be the other cycle edges at $x$ and $z$, respectively. We will arrange that all three are occupied.

	An unstuck cycle has at least two degree-two vertices. Indeed, every $F$-cycle is even, and removing pairwise nonincident edges leaves an even number of degree-two vertices. If $e_0$ is a gap, follow $C_r$ from $x$ along $e_0$, away from $z$, to a degree-two vertex. Apply \cref{lem:gap-transport} to fill $e_0$; this preserves $e_1$ and makes $x$ degree two. If $e_2$ is a gap, follow the cycle from $z$ along $e_2$, away from $x$, to another degree-two vertex before reaching $x$. Such a vertex exists by the same parity argument. Applying \cref{lem:gap-transport} on this path fills $e_2$ while preserving both edges at $x$. Thus both ends of $e_1$ have degree two.

	Transfer the gap $e$ from $C_{r-1}$ to $e_1$. The cycle $C_{r-1}$ is now unstuck and still carries a gap: before the transfer it was an alternating cycle of length at least four, and only one of its gaps was filled. This shortens the distance to an unstuck cycle. Induction gives an unstuck $C$ carrying a gap. If $f$ has already become a gap we are done; otherwise apply the first case.

	Finally, suppose $C$ has no gap. Since $k\geq1$, choose a shortest path $C=C_0,\ldots,C_r$ in $H$ to a cycle with a gap. The preceding cycles are fully occupied. Let $x\in C_r$ be the endpoint of a transfer edge to $C_{r-1}$. If $x$ sees no gap, its two cycle edges are occupied, so the occupied-neighbor case above moves a gap onto one of them. Transfer this gap to $C_{r-1}$. That cycle now has a gap and remains unstuck, since its length is at least four. Induction moves a gap to $C$, where the first case covers $f$.

	Every slide used above changes only $F$-edges, and every completed transfer returns to a state contained in $F$. Swaps preserve the total number of edges, so the final state is $F\setminus D'$ for exactly $k$ deleted edges, including $f$, as claimed.
\end{proof}

As, more or less, a corollary of this proof, we obtain the following fact.

\begin{lem}\label{lem:F-is-T}
	Let $F$ be a $2$-factor of $G$ and let $D$ be a set of $k$ edges belonging to both $F$ and $T$, with $\Gamma=F\setminus D\in\calO_k(G)$. If $N(\Gamma)$ is maximal, then $F=T$.
\end{lem}
\begin{proof}
	Suppose $F\ne T$. Both $2$-factors have $|V(G)|$ edges, so some edge $f$ belongs to $F\setminus T$. Since $D\subseteq T$, this edge is occupied in $\Gamma$. The standing hypotheses give $|V(G)|>2k$, so \cref{lem:edge-swaps} supplies a reachable state $F\setminus D'$ with $|D'|=k$ and $f\in D'$. Comparing overlaps gives
	\[
		q(F\setminus D')-q(F\setminus D)
		= k-|D'\cap T|=|D'\setminus T|>0.
	\]
	This contradicts maximality of $N(\Gamma)$, so $F=T$.
\end{proof}

We now have everything in order to prove the last main lemma.

\begin{lem}\label{lem:gap-states-connected}
	Any two states $T\setminus D,T\setminus D'\in\calO_k(G)$, obtained by removing $k$ edges of $T$, are connected by a sequence of swaps.
\end{lem}
\begin{proof}
	Form the graph $H$ of cycles of $T$. If $T$ has more than one cycle, choose a leaf $C$ of a spanning tree $H_0\subseteq H$, and a transfer edge $xy$ with $x\in C$ and $y$ outside $C$. Deleting $C$ leaves the other cycles connected by $H_0-C$, so the induced host $G-V(C)$ is connected. If $T$ has just one cycle, take it as $C$ and choose any vertex $x$; no transfer edge will be needed.

	Label the edges of $C$ sequentially by $e_1,f_1,\ldots,e_n,f_n$, with $x$ the common endpoint of $e_n$ and $f_n$. Bipartiteness makes the cycle even, and its length bound gives $n>k$. Fix the target $D_* = \{e_1,\ldots,e_k\}$. These edges are pairwise nonincident, so $T\setminus D_*$ is a state. We show that every input state reaches this same target.

	If $C$ initially carries a gap, use \cref{lem:edge-swaps} to place a gap on $e_1$, unless it is already a gap. If $C$ initially has no gap, first use the transfer step below with $m=0$, then place the first gap on $e_1$. Suppose now that $e_1,\ldots,e_m$ are gaps, where $1\leq m<k$. If $e_{m+1}$ is already a gap, increase $m$. Otherwise, if an unplaced gap remains on $C$, take the first such gap along the forward arc $e_{m+1},f_{m+1},\ldots,e_n$. All intervening edges between placed gaps, and the closing edge $f_n$, are occupied, so an unplaced gap must occur on this arc. Traverse the path from the chosen gap back to $e_{m+1}$ and apply \cref{lem:gap-transport}, using the occupied edge $f_m$ as guard. The path avoids all placed gaps, so this produces gaps on $e_1,\ldots,e_{m+1}$. Continue until all $k$ gaps are placed or no unplaced gap remains on $C$.

	For the transfer step, suppose the gaps on $C$ are exactly $e_1,\ldots,e_m$, with $0\leq m<k$. The remaining $\ell=k-m>0$ gaps lie outside $C$. Since $n>k$, the three edges $f_{n-1},e_n,f_n$ are occupied. If a gap is incident to $y$, transfer it to $e_n$. Otherwise, restrict the host, factor, and state to the vertices outside $C$. The restricted host is connected, the restricted factor is a $2$-factor, and the restricted state has $\ell$ chains. A remaining $T$-cycle has more than $2k\geq2\ell$ vertices, so the restricted host also has more than $2\ell$ vertices. Thus \cref{lem:edge-swaps}, with chain count $\ell$, moves a gap onto an occupied factor edge $wy$ at $y$. Restoring the fixed state on $C$ throughout this sequence gives valid swaps in the original host: the endpoint counts on the two vertex sets add, and all placed gaps on $C$ are unchanged. Transfer the gap $wy$ to $e_n$, then resume gathering on $C$.

	In the single-cycle case, an unplaced gap must remain on $C$ whenever $m<k$, so gathering alone suffices. In all cases, each placement increases $m$, and after $k$ placements the gap set is exactly $D_*$. Apply this construction to both $D$ and $D'$, then reverse the second sequence to connect the two original states.
\end{proof}

\section{Example application}\label{sec:application}
\suppressfloats[t] 

\floatplacement{figure}{t}
\begin{figure}\centering
\definecolor{indigo}{HTML}{1B1F8A}\definecolor{lavender}{HTML}{D1D3F2}%
\begin{minipage}[c]{0.37\linewidth}\centering
\begin{tikzpicture}[x=\linewidth, y=0.9326\linewidth, font=\footnotesize]   
  \node[anchor=north west, inner sep=0pt] at (0,0) {\includegraphics[width=\linewidth]{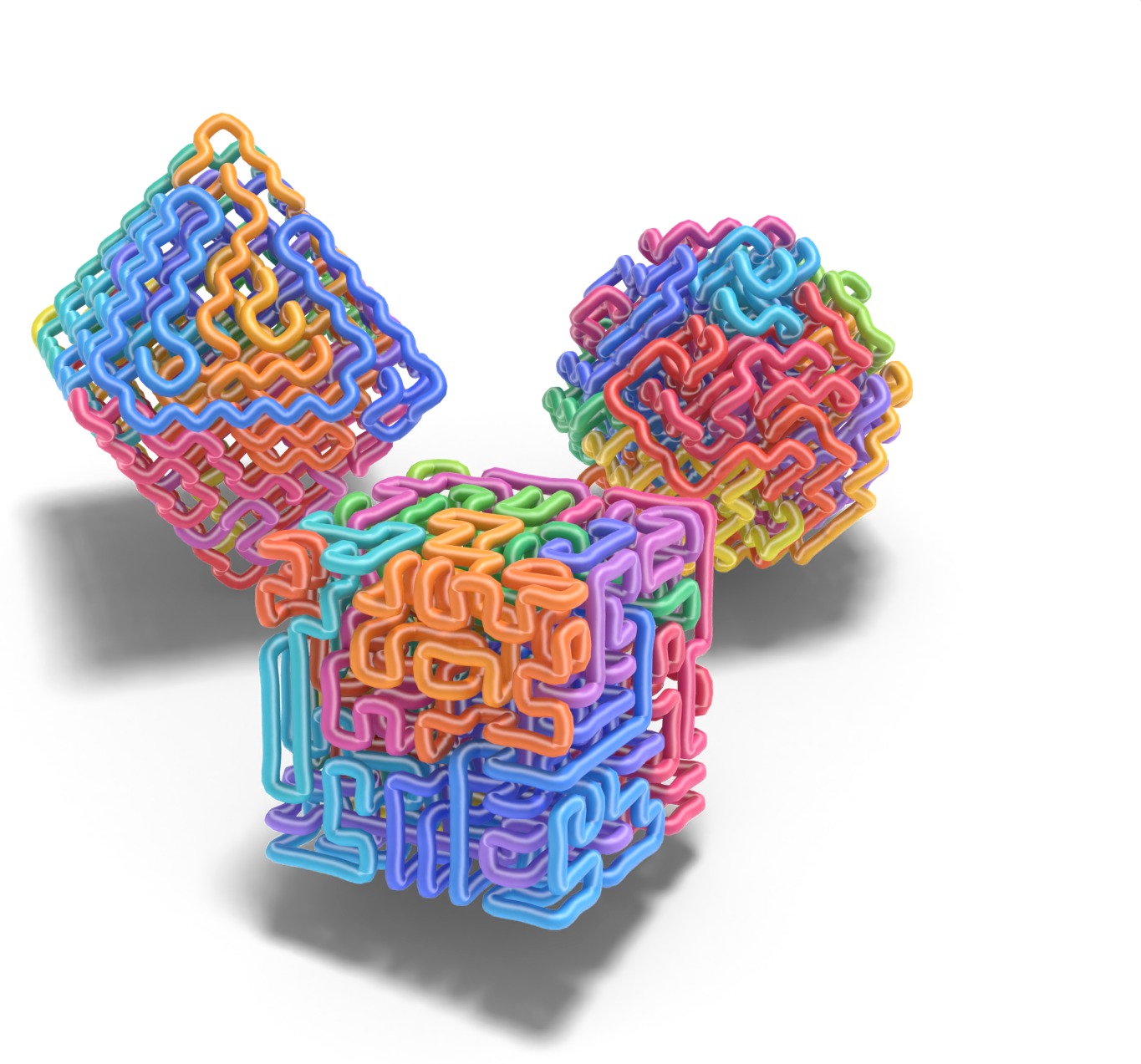}};
  \node[anchor=south] at (0.20,-0.09) {octahedron, 888};
  \node[anchor=south] at (0.66,-0.18) {ball, 858};
  \node[anchor=west] at (0.66,-0.86) {cube, 1,000};
\end{tikzpicture}
\end{minipage}\hfill
\begin{minipage}[c]{0.61\linewidth}\centering\footnotesize
\begin{tikzpicture}
  \begin{axis}[width=\linewidth, height=0.70\linewidth, ymode=log, xmin=0, xmax=7.3, ymin=2.8, ymax=60,
      axis x line*=bottom, axis y line*=left, xtick={0,1,...,7}, ytick={3,5,10,20,40}, yticklabels={3,5,10,20,40},
      minor tick num=0, minor y tick num=0, yminorticks=false,
      xlabel={$\ln\,[1/(1-p_{\mathrm{knot}})]$}, ylabel={mean crossing number},
      legend to name={dai doyle legend}, legend columns=-1, legend cell align=left,
      legend style={draw=none, fill=none, font=\footnotesize, /tikz/every even column/.append style={column sep=1.1em}}, clip=false]
    \addplot[red, domain=0:7.3, samples=120, line width=0.7pt] {exp(-0.0467*x^2 + 0.6988*x + 1.1132)};
    \addlegendentry{Dai and Doyle}
    \addplot[indigo, domain=0.001:7.3, samples=120, line width=0.7pt] {3.1432 + 2.8003*x^1.2398};
    \addlegendentry{our fit}
    \addplot[only marks, mark=*, mark size=1.9pt, draw=black, fill=lavender, line width=0.4pt] coordinates {(0.09802,3.3513) (0.11195,3.3011) (0.26982,3.6922) (0.58384,4.5924) (0.71072,4.8729) (0.58629,4.5409) (0.37808,3.9781) (0.74930,5.0494) (1.48737,7.6397) (1.11998,6.1624) (1.21930,6.5785) (2.10389,10.0436) (1.67758,7.9663) (2.04953,9.5435) (2.57020,11.9119) (3.68330,17.2838) (3.42084,15.9865) (3.70244,17.2987) (4.29530,20.2504) (4.11219,19.3649) (6.13308,30.3769) (7.06958,35.4433)};
    \addlegendentry{balls}
    \addplot[only marks, mark=diamond*, mark size=2.3pt, draw=black, fill=black] coordinates {(0.11324,3.3149) (0.16731,3.4872) (0.25897,3.7125) (0.39915,4.0996) (0.74047,5.0806) (0.99775,5.8994) (1.14592,6.3555) (1.60001,8.0566) (2.35875,11.3156) (2.92884,14.0924) (3.33508,15.8686) (4.18998,20.3525) (5.66403,28.3642) (6.88397,34.8462)};
    \addlegendentry{octahedra}
    \addplot[only marks, mark=square*, mark size=1.9pt, draw=red, fill=white, line width=0.6pt] coordinates {(0.00980,3.0406) (0.22743,3.6630) (1.00769,5.8968) (1.41195,7.2427) (1.98202,9.3628) (2.75709,12.7865) (3.57256,16.6592) (4.62431,22.0043) (6.08279,29.6154)};
    \addlegendentry{boxes, simple cubic lattice}
    \draw[black, line width=0.4pt] (axis cs:0.09802,3.3405) -- (axis cs:0.09802,3.3513);
    \draw[black, line width=0.4pt] (axis cs:0.11195,3.2938) -- (axis cs:0.11195,3.3011);
    \draw[black, line width=0.4pt] (axis cs:0.26982,3.6804) -- (axis cs:0.26982,3.6922);
    \draw[black, line width=0.4pt] (axis cs:0.58384,4.5730) -- (axis cs:0.58384,4.5924);
    \draw[black, line width=0.4pt] (axis cs:0.71072,4.8464) -- (axis cs:0.71072,4.8729);
    \draw[black, line width=0.4pt] (axis cs:0.58629,4.5063) -- (axis cs:0.58629,4.5409);
    \draw[black, line width=0.4pt] (axis cs:0.37808,3.9532) -- (axis cs:0.37808,3.9781);
    \draw[black, line width=0.4pt] (axis cs:0.74930,4.9912) -- (axis cs:0.74930,5.0494);
    \draw[black, line width=0.4pt] (axis cs:1.48737,7.2709) -- (axis cs:1.48737,7.6397);
    \draw[black, line width=0.4pt] (axis cs:1.11998,6.0192) -- (axis cs:1.11998,6.1624);
    \draw[black, line width=0.4pt] (axis cs:1.21930,6.3845) -- (axis cs:1.21930,6.5785);
    \draw[black, line width=0.4pt] (axis cs:2.10389,9.0678) -- (axis cs:2.10389,10.0436);
    \draw[black, line width=0.4pt] (axis cs:1.67758,7.5322) -- (axis cs:1.67758,7.9663);
    \draw[black, line width=0.4pt] (axis cs:2.04953,8.8073) -- (axis cs:2.04953,9.5435);
    \draw[black, line width=0.4pt] (axis cs:2.57020,10.4772) -- (axis cs:2.57020,11.9119);
    \draw[black, line width=0.4pt] (axis cs:3.68330,13.7948) -- (axis cs:3.68330,17.2838);
    \draw[black, line width=0.4pt] (axis cs:3.42084,13.0277) -- (axis cs:3.42084,15.9865);
    \draw[black, line width=0.4pt] (axis cs:3.70244,13.8007) -- (axis cs:3.70244,17.2987);
    \draw[black, line width=0.4pt] (axis cs:4.29530,15.9479) -- (axis cs:4.29530,20.2504);
    \draw[black, line width=0.4pt] (axis cs:4.11219,15.0567) -- (axis cs:4.11219,19.3649);
    \draw[black, line width=0.4pt] (axis cs:6.13308,21.7703) -- (axis cs:6.13308,30.3769);
    \draw[black, line width=0.4pt] (axis cs:7.06958,24.3873) -- (axis cs:7.06958,35.4433);
    \draw[black, line width=0.4pt] (axis cs:0.11324,3.3075) -- (axis cs:0.11324,3.3149);
    \draw[black, line width=0.4pt] (axis cs:0.16731,3.4775) -- (axis cs:0.16731,3.4872);
    \draw[black, line width=0.4pt] (axis cs:0.25897,3.7015) -- (axis cs:0.25897,3.7125);
    \draw[black, line width=0.4pt] (axis cs:0.39915,4.0900) -- (axis cs:0.39915,4.0996);
    \draw[black, line width=0.4pt] (axis cs:0.74047,5.0331) -- (axis cs:0.74047,5.0806);
    \draw[black, line width=0.4pt] (axis cs:0.99775,5.8004) -- (axis cs:0.99775,5.8994);
    \draw[black, line width=0.4pt] (axis cs:1.14592,6.2017) -- (axis cs:1.14592,6.3555);
    \draw[black, line width=0.4pt] (axis cs:1.60001,7.6043) -- (axis cs:1.60001,8.0566);
    \draw[black, line width=0.4pt] (axis cs:2.35875,9.9213) -- (axis cs:2.35875,11.3156);
    \draw[black, line width=0.4pt] (axis cs:2.92884,11.6874) -- (axis cs:2.92884,14.0924);
    \draw[black, line width=0.4pt] (axis cs:3.33508,12.7572) -- (axis cs:3.33508,15.8686);
    \draw[black, line width=0.4pt] (axis cs:4.18998,15.3871) -- (axis cs:4.18998,20.3525);
    \draw[black, line width=0.4pt] (axis cs:5.66403,19.8900) -- (axis cs:5.66403,28.3642);
    \draw[black, line width=0.4pt] (axis cs:6.88397,23.4343) -- (axis cs:6.88397,34.8462);
    \draw[black, line width=0.4pt] (axis cs:0.00980,3.0339) -- (axis cs:0.00980,3.0406);
    \draw[black, line width=0.4pt] (axis cs:0.22743,3.6579) -- (axis cs:0.22743,3.6630);
    \draw[black, line width=0.4pt] (axis cs:1.00769,5.8006) -- (axis cs:1.00769,5.8968);
    \draw[black, line width=0.4pt] (axis cs:1.41195,6.9861) -- (axis cs:1.41195,7.2427);
    \draw[black, line width=0.4pt] (axis cs:1.98202,8.6742) -- (axis cs:1.98202,9.3628);
    \draw[black, line width=0.4pt] (axis cs:2.75709,11.0849) -- (axis cs:2.75709,12.7865);
    \draw[black, line width=0.4pt] (axis cs:3.57256,13.6303) -- (axis cs:3.57256,16.6592);
    \draw[black, line width=0.4pt] (axis cs:4.62431,16.9613) -- (axis cs:4.62431,22.0043);
    \draw[black, line width=0.4pt] (axis cs:6.08279,21.4673) -- (axis cs:6.08279,29.6154);
  \end{axis}
  \begin{axis}[width=\linewidth, height=0.70\linewidth, xmin=0, xmax=7.3, ymin=0, ymax=1,
      axis x line*=top, axis y line=none, xtick={0,1,...,7},
      xticklabels={0.000,0.632,0.865,0.950,0.982,0.993,0.998,0.999}, xlabel={$p_{\mathrm{knot}}$}]
  \end{axis}
\end{tikzpicture}
\end{minipage}

\smallskip
{\footnotesize\pgfplotslegendfromname{dai doyle legend}}
\caption{Left: Hamilton cycles sampled by SAMC that fill an octahedron and a ball on the diamond lattice and a cube on the simple cubic
lattice, coloured by position along the cycle and labelled with their numbers of sites. The three are drawn in one scene with the same
tube radius, with the lattices scaled to the same volume per site. Right: mean crossing number of knotted Hamilton cycles, without bending stiffness, against the knotting probability
$p_{\mathrm{knot}}$ of the region they fill: on the diamond lattice, 22 balls of 128 to 1,928 sites and 14 octahedra with $\{111\}$ faces
of 140 to 1,892 sites; on the simple cubic lattice, 9 rectangular boxes of 64 to 1,728 sites. Each marker is the mean number
of crossings of the simplified diagrams, an upper bound for the mean crossing number; the line below it runs down to the mean span of the
Jones polynomial, a lower bound. The red curve is the relation of Dai and Doyle for chains at lower density, and the indigo curve
is our fit $\langle N\rangle = 3.14 + 2.80\,x^{1.24}$ to the upper bounds, where $x = \ln[1/(1-p_{\mathrm{knot}})]$. Standard errors (estimated by jackknife) are no larger than the size of the plot markers [check me before posting preprint].}
\label{fig:dai doyle}
\end{figure}
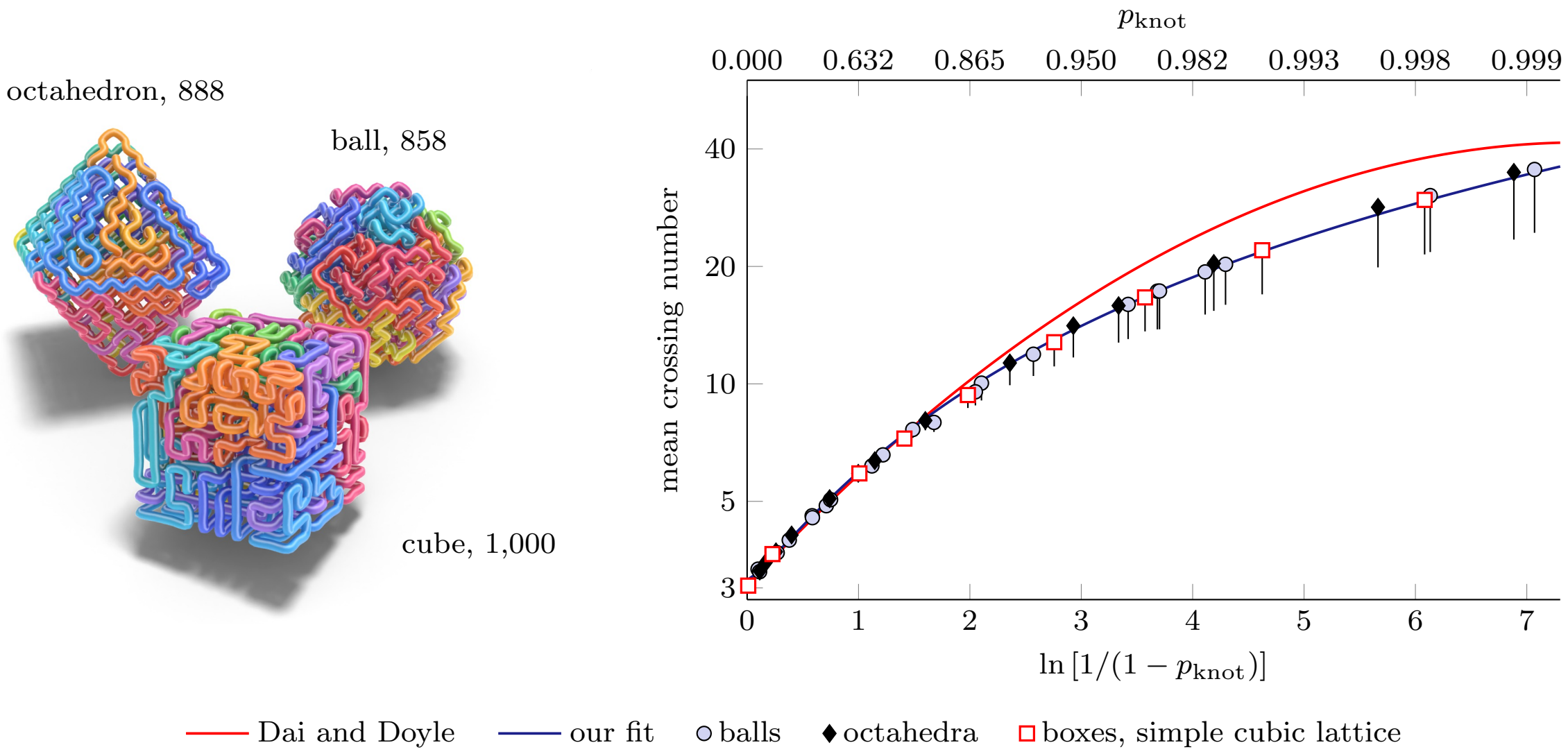

\floatplacement{figure}{tbp}

Our main theorem allows us to rigorously validate SAMC as a sampler for Hamiltonian paths and cycles on a wide variety of graphs. To give an example of the usefulness of this method, we reconsidered the fascinating simulation results of Dai and Doyle~\cite{daiUniversalKnotSpectra2018} on the relationship between knot probability and knot complexity for self-avoiding random curves in confinement. They demonstrated the striking relationship $\langle N_\text{cross} \rangle \simeq 4/\sqrt{1-p} - 1$ between the knot probability $p$ and the average (topological) crossing number $N_\text{cross}$ of knots observed, with a corrected fit when $p > 0.96$. They observed that this relationship held for a wide variety of confined geometries for occupancy fractions up to about $0.25$. Knotting at full occupancy has been studied in Hamiltonian cycles of boxes in the cubic lattice by Mansfield~\cite{mansfieldKnotsHamiltonCycles1994}, by Lua, Borovinskiy and Grosberg~\cite{luaFractalStatisticalProperties2004}, and by Lua, Moore and Grosberg~\cite{luaUnderknottedOverknottedPolymers2005}, who stressed the importance of ergodic sampling. Janse van Rensburg, Orlandini and Tesi~\cite{jansevanrensburgRelativeKnotProbabilities2025} followed the relative knot probabilities of lattice polygons confined to a cube up to concentrations approaching the Hamiltonian state.

Since our sampler allows us to get uniform ensembles of knots at essentially full occupancy, we were interested in seeing whether Dai and Doyle's master curve would still apply. We tried three different models: octahedra in the diamond lattice, (approximate) spheres in the diamond lattice, and cubic boxes in the simple cubic lattice, chosen to produce graphs that satisfy the hypotheses of~\autoref{thm:main} with $k=1$. 

We ran SAMC with a Metropolis acceptance rule~\cite{Metropolis:1953in} whose stationary distribution gives a state with $r$ rings weight $w^r e^{Ba}$, where $a = 1$ if the two ends of the chain are lattice neighbours that are not joined by an edge of the chain, and $a = 0$ otherwise. We took $w = 0.1$ on the diamond lattice and $w = 0.03$ on the cubic lattice and chose $B$ between $4$ and $9.5$ for each region from a short preliminary run. We kept only the states with $r = 0$ and $a = 1$: adding the missing edge to such a state gives a Hamiltonian cycle. The bias does not disturb uniformity. Every state we kept has the same weight, so the states we kept are uniformly distributed, and each Hamiltonian cycle on $n$ sites arises from exactly $n$ of them, one for each edge that can be deleted. We wrote the sampler with the assistance of Claude Code. As a check on the implementation, we compared the sampler's visit frequencies with exact enumeration of all states on small regions in both lattices. Every run was $4 \times 10^9$ attempted moves, of which between $22\%$ and $34\%$ were accepted. We recorded the state every $40{,}000$ moves and discarded the first $20\%$ of each run. We made two independent runs for each of the 45 regions, and more for the 14 regions where unknotted cycles are rarest, up to 85 runs for the largest ball, in order to resolve the knot probability. This left between 25{,}000 and 786{,}000 cycles per region and 4.9 million cycles in all, with at least 430 unknotted cycles in every region. The 414 runs took between 6 minutes and 4 hours each on one core of a compute cluster, and 625 core-hours in all. We estimated statistical errors by a delete-one jackknife over eight time blocks per run.

We decided whether each cycle was knotted as it was sampled, using Knoodle~\cite{schumacherKnoodle} as a library: a cycle is knotted if a prime summand of its simplified diagram has nonzero Vassiliev invariant $v_2$ or determinant other than $1$, and unknotted if the diagram simplifies to no crossings. This settled all but one cycle in 2{,}100. We identified those separately and found all of them to be knotted. The knot probability of a region uses all of its runs. For the first two runs in each region we also identified the knot type of each cycle with Knoodle, which simplifies the diagram of the cycle, splits it into prime summands, and identifies prime knots of up to 13 crossings. The crossing number of an identified summand is known. For a summand that Knoodle could not identify, the number of crossings in its simplified diagram is an upper bound on the crossing number, and the span of the Jones polynomial, which we computed from that diagram with Regina, is a lower bound~\cite{kauffmanStateModelsJones1987,murasugiJONESPOLYNOMIALSCLASSICAL}. Adding over summands bounds the crossing number of the cycle from both sides, since crossing number is subadditive under connected sum and the span is additive. \autoref{fig:dai doyle} shows the mean of each bound over the knotted cycles of a region.

We found that their data fit cleanly to the power law $\langle N_\text{cross} \rangle \simeq 3.29 + 2.37 x^{1.52}$ where the variable $x = \ln \frac{1}{1-p}$ and $p$ is the knot probability\footnote{Dai and Doyle also use $x$ as a variable: we note that if the unknot fraction $1-p \sim e^{-n/n_0}$ then $n_0$ is the characteristic length of knotting and $x = n/n_0$-- a natural measurement of the length of the curve. Mansfield~\cite{mansfieldKnotsHamiltonCycles1994} and later Lua~\cite{luaFractalStatisticalProperties2004} propose this exponential decay model for unknot probability with $n_0 \sim 196$. Our data is consistent with $n_0 \sim 200$ if $n$ is the number of sites in the lattice.}. On the other hand, the upper bound for crossing number for our fully packed data fits well to $\langle N_\text{cross} \rangle \simeq 3.14 + 2.80\,x^{1.24}$ as shown in \autoref{fig:dai doyle} and does not fall on Dai and Doyle's curve. We believe these upper bounds to be essentially correct, as~\texttt{Knoodle} is experimentally very effective at reducing crossing number~\cite{cantarellaHardUnknotsAre}, but we show the best lower bounds on $\langle N_\text{cross} \rangle$ which we can prove as lines extending below the plot markers. 

\section{Conclusions}

There are many other situations in which a sampler for mixed chains and rings is desirable; especially when we can vary the underlying lattice. Our theorem supports SAMC as a useful tool for these tasks. The largest remaining question is mixing time: at the moment, we have only experimental evidence that SAMC mixes efficiently. It would be highly desirable to prove a theorem. We also have various examples where SAMC is not ergodic, such as the graph in~\autoref{fig:not ergodic}, but so far we have not found a clean description of graphs where SAMC fails to be ergodic. It would be very interesting to do so. We are not certain why Dai and Doyle's master curve does not match ours. We note that they estimated crossing numbers by a ``pulling'' procedure in LAMMPS which might have been less effective than Knoodle. That would explain at least some of the difference between curves. It would be very interesting to construct a new partial-occupancy sampler and compare the results. 

\definecolor{neIndigo}{HTML}{1B1F8A}
\definecolor{neLavender}{HTML}{D1D3F2}
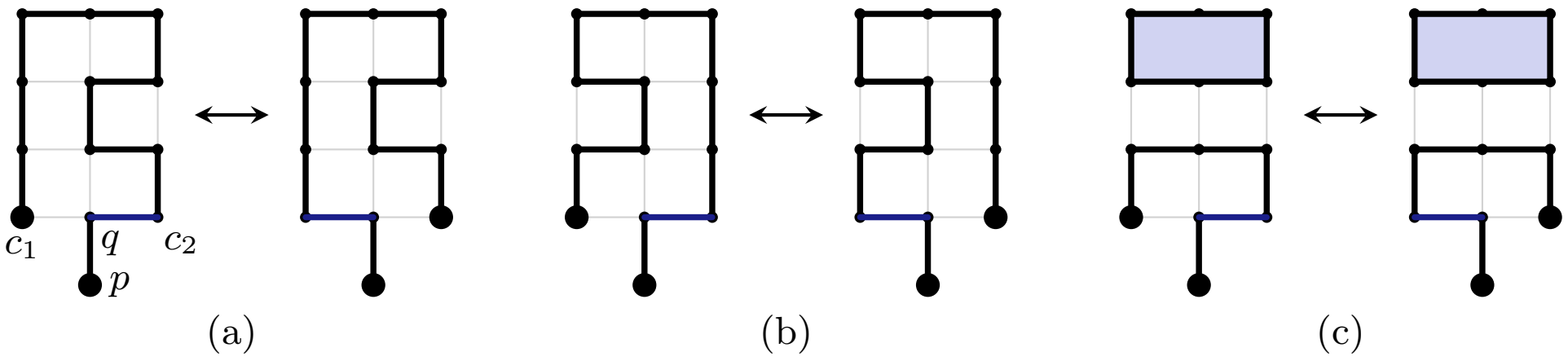
\begin{figure}[htb]
\centering
\begin{tikzpicture}[
    lat/.style={gray!35, line width=0.4pt},
    conf/.style={line width=1.4pt, line cap=round, line join=round},
    ring/.style={conf, fill=neLavender},
    moving/.style={conf, neIndigo},
    dot/.style={circle, fill=black, inner sep=0pt, minimum size=2.6pt},
    endpt/.style={circle, fill=black, inner sep=0pt, minimum size=5.5pt},
    lbl/.style={font=\small},
    captext/.style={font=\small, align=center},
  ]
  \newcommand{\neRegion}{%
    \draw[lat] (0,0) grid (2,3);
    \draw[lat] (1,-1) -- (1,0);
    \foreach \x in {0,1,2} \foreach \y in {0,...,3} \node[dot] at (\x,\y) {};
    \node[endpt] at (1,-1) {};
    \draw[conf] (1,-1) -- (1,0);}
  \newcommand{\neLeft}{\draw[moving] (1,0) -- (2,0); \node[endpt] at (0,0) {};}
  \newcommand{\neRight}{\draw[moving] (1,0) -- (0,0); \node[endpt] at (2,0) {};}
  \newcommand{\nePathA}{\draw[conf] (0,0) -- (0,3) -- (2,3) -- (2,2) -- (1,2) -- (1,1) -- (2,1) -- (2,0);}
  \newcommand{\nePathB}{\draw[conf] (0,0) -- (0,1) -- (1,1) -- (1,2) -- (0,2) -- (0,3) -- (2,3) -- (2,0);}
  \newcommand{\nePathC}{%
    \filldraw[ring] (0,2) -- (2,2) -- (2,3) -- (0,3) -- cycle;
    \draw[conf] (0,0) -- (0,1) -- (2,1) -- (2,0);}
  \newcommand{\nePair}[3]{%
    \begin{scope}[xshift=#1, scale=0.55]
      \neRegion #2 \neLeft
    \end{scope}
    \draw[stealth-stealth, thick] ([xshift=#1]1.4,0.83) -- ([xshift=#1]2.0,0.83);
    \begin{scope}[xshift=#1, xshift=2.3cm, scale=0.55]
      \neRegion #2 \neRight
    \end{scope}
    \node[captext] at ([xshift=#1]1.7,-0.95) {#3};}

  \nePair{0cm}{\nePathA}{(a)}
  \nePair{4.5cm}{\nePathB}{(b)}
  \nePair{9cm}{\nePathC}{(c)}

  \begin{scope}[scale=0.55]
    \node[lbl, right=1pt] at (1,-1) {$p$};
    \node[lbl] at (1.3,-0.38) {$q$};
    \node[lbl, below=1pt] at (0,0) {$c_1$};
    \node[lbl] at (2.35,-0.38) {$c_2$};
  \end{scope}
\end{tikzpicture}
\caption{SAMC with one chain is not ergodic on this region: a $3 \times 4$ box with one more
site $p$ (a pore) attached to the middle site $q$ of a short side. The region has exactly six
states, and swaps connect only the two states of each pair (a)--(c). Chains are drawn in black
with their endpoints as large dots, and the ring in (c) is filled. Since $p$ has degree~$1$, it
is always an end of the chain. The site $q$ is not the other end, or rings would have to cover
the other $11$ sites, and rings have even length. Nor can the second edge at $q$ go up, or both
corners $c_1$ and $c_2$ beside $q$ would be ends. So $q$ is joined to one corner (indigo), and
the other corner is the free end of the chain. The only unoccupied edge at the free end goes to
$q$, so the only swap adds that edge and deletes the indigo one, since deleting $qp$ would leave
$p$ isolated; $p$ itself has no unoccupied edges. The region has no $2$-factor, so
\cref{thm:samc-connected} does not apply. The same argument applies to every $3 \times 2m$ box
with a pore placed this way, so its states pair up too; exact enumeration finds
$2 \cdot 3^{m-1}$ of them for $m \le 5$.}
\label{fig:not ergodic}
\end{figure}

\section*{Acknowledgements} The authors are grateful to many colleagues for helpful discussions, especially Cristian Micheletti and Enrico Fornasa for introducing us to the Self-Assembly Monte Carlo sampler and the backbiting problem. The authors also thank SISSA for hosting one of us (Cantarella) during the initial discussions that led to this project. The authors gratefully acknowledge OpenAI for providing complimentary access to ChatGPT through the ChatGPT for Academic Researchers program, and Anthropic for providing access to Claude through the Claude Team plan for scientists. This study was supported in part by resources and technical expertise from the Georgia Advanced Computing Resource Center, a partnership between the University of Georgia's Office of Research and Office of the Vice President for Information Technology.

\smallskip\noindent
\textit{AI disclosure.} The first version of the proof of \cref{thm:samc-connected} was obtained with substantial assistance from Claude Fable 5.1 (Anthropic) and GPT Astra 6.0 (OpenAI); the authors then redesigned it into the form given here. Claude Code (Anthropic), running Claude Fable 5.2 and Claude Opus 5.5, assisted with literature search, with checking the theorem by computer on small examples, with writing the sampler, analysis programs and figures for \cref{sec:application}, and with drafting and proofreading the text. The authors checked the proof by hand, validated the sampler against exact enumeration on small regions, checked every cited source against the original, and take full responsibility for the content of the manuscript. A Lean 4 verification of the main theorem and supporting lemmas is available at~\cite{cantarellaConnectivitySAMCState2026}. Claude Fable 5.2 wrote the Lean source and OpenAI Codex checked it; one of us (Cantarella) verified by hand that its formal statement matches \cref{thm:samc-connected}, and the source compiles in Lean 4.36.0 with Mathlib, so Lean's kernel has checked every proof. This Lean source is registered with Palomar~\cite{cantarellaConnectivitySAMCState2026a}, which checked the proof with Lean's kernel and two independent kernels; Palomar's AI review of the formal statement against \cref{thm:samc-connected} found no problems.

\data{The programs that made the sampling runs in \cref{sec:application}, with instructions for repeating them, and the raw output of our own runs, with the knot type verdicts and crossing number bounds for the sampled cycles, are openly available from Zenodo~\cite{cantarellaKnottingFullyPacked2026} at \url{https://doi.org/10.5281/zenodo.24870992}.}

\bibliographystyle{iopart-num-doi}
\bibliography{references}

\end{document}